\documentclass[]{aastex631}

\usepackage{rotating}
\usepackage{graphicx}
\usepackage{amsmath}
\usepackage{physics}
\usepackage{diagbox}
\usepackage{extarrows}
\usepackage{overpic}

\DeclareUnicodeCharacter{2212}{-}

\shorttitle{Unraveling the Day When Solar Wind Died: Insight From Global MHD Simulations }
\shortauthors{Kumar et al.}
\graphicspath{{./}{figures/}}

\begin{document}
\title{Unraveling the Day When Solar Wind Died: Insight From Global MHD Simulations } 

\author[0000-0002-3902-5526]{Sandeep Kumar}
\affiliation{Udaipur Solar Observatory, Physical Research Laboratory, Udaipur, 313001, India}

\author[0000-0002-0452-5838]{Nandita Srivastava}
\affiliation{Udaipur Solar Observatory, Physical Research Laboratory, Udaipur, 313001, India}

\begin{abstract}

On 11 May 1999, the solar wind nearly vanished at L1, resulting in exceptionally low in situ plasma densities measured by the WIND and ACE spacecraft at L1. These unusually low densities, i.e., $<$  1 $cm^{-3}$, persisted for more than a day. Previous studies have investigated this solar wind disappearance (SWD) event from various perspectives, including its solar source, compositional signatures, and impacts on the magnetosphere of the Earth. In this work, we perform the first global MHD simulation of this event. We successfully reproduce the key in-situ signatures of the event by introducing a data-constrained compression region/pulse at the inner boundary of the simulation domain. The MHD simulations reproduce the characteristic density depletion observed at L1. Through an ensemble study spanning a wide range of inserted pulse parameters, we investigate how the properties of the inserted pulse at the inner boundary influence the resulting heliospheric evolution. We identify two distinct mechanisms that can produce SWD at L1: blocking of the ambient solar wind by the inserted slow pulse and the overexpansion of a fast pulse itself.  The simulated output at L1 for each mechanism showed a distinct dependence on the input pulse parameters. We found that over-expansion does not appear to be responsible for the present event. The velocity of the pulse plays a crucial role in determining the mechanism responsible for producing SWD at L1.  In addition, the spatial extent and density of the inserted pulse are found to be crucial in producing the exceptionally low densities observed during the event. We conclude that the observed low-density interval resulted from a large-scale heliospheric structure propagating under specific physical conditions. 

\end{abstract}

\section{Introduction} 
\label{sec:intro}
Solar wind is the continuous outflow of plasma from the outer atmosphere of the Sun. It plays a crucial role in determining the trajectory of coronal mass ejections (CMEs), which can cause geomagnetic storms on Earth \citep{Wang:2004,sach:2015,sach:2017,kumar:2023,kumar:2024}. Co-rotating interaction regions (CIRs) and stream interaction regions (SIRs) in the ambient solar wind can also trigger geomagnetic storms at Earth. In general, the solar wind density and velocity are found to be inversely correlated at L1, suggesting an approximately constant mass flux in the heliosphere. Under typical conditions, solar wind densities at L1 lie in the range of 5-8 $\mathrm{cm^{-3}}$ \citep{zhou:2020}.

On 11 May 1999, the solar wind observed at L1 exhibited highly unusual behavior. The plasma density dropped to extremely low values ($< 1~\mathrm{cm^{-3}}$), far below its typical range of $6$-$8 ~\mathrm{cm^{-3}}$. The solar wind velocity also decreased significantly, reaching values much lower than those in the surrounding intervals. This anomalous state persisted for more than $24$~hours and has since become widely known in the community as the ``day the solar wind disappeared'' \citep{lock:2001}.  \cite{rich:2000} studied the low-density solar wind events observed during solar cycles 20-23. They reported that 2/3 of the events with solar wind density $<~1~\mathrm{cm^{-3}}$ were associated with transient solar wind structures such as ejecta, post-shock or CIRs. However, they reported that the 11 May 1999 event was not associated with ejecta or a CIR.

This event had a pronounced impact on the magnetosphere of the Earth, causing the bow shock to expand outward to $\approx 60 ~R_\oplus$, compared to its nominal position near $\approx 10~R_\oplus$ \citep{le1:2000}. A similar solar wind disappearance (SWD) event was more recently reported at Mars on 25 December 2022 \citep{mars:2023}.  Through simulation of the Martian magnetosphere  they reported that during this event, the magnetosphere of Mars expanded by thousands of kilometers. More recently, \cite{ma:2025} investigated the response of the Martian atmosphere during the same event, with particular emphasis on the impact of the solar wind density on plasma interactions and ion escape rates using a multi-fluid magnetohydrodynamic (MHD) model \citep{ma:2019}. Their results showed that the solar wind density plays a key role in governing the plasma interaction, leading to a significant expansion of the interaction region.

Numerous studies have been carried out on various aspects of the 11 May 1999 SWD event. Using  interplanetary scintillation (IPS), Advanced Composition Explorer \citep[ACE;][]{ace:1998},  Solar and Heliospheric Observatory's Michelson Doppler Imager \citep[SOHO/MDI;][]{mdi:1995} magnetograms, and He I 10830 Å coronal hole (CH) observations, \cite{jan:2005} traced the 11 May 1999 SWD event to a small positive-polarity region near active region (AR) 8525. \cite{jan_comp:2008} located the solar sources of the two more disappearance events in March and May 2002 and showed that like the 11 May 1999 event, these events too originated in CH-AR complexes located at central meridian and are characterized by highly nonradial solar wind outflows. \cite{jan_ch_ar:2008} found that the source region of the 11 May 1999 SWD event underwent significant evolution at the CH–AR boundary, where a shrinking coronal hole and the emergence of new EUV loops were spatially and temporally correlated with emerging magnetic flux observed in MDI magnetograms. \cite{bala:2003} using IPS observations reported that the actual morphology of the associated structure in the helisophere was that of a “void-within-a-void”.

One of the key features of the 11 May 1999 SWD event was the highly non-radial flow ($\phi_v \approx -20 ^\circ$) at L1. More recently, \cite{rout:2023} studied 12 events covering the period 1995–2017, showing highly non-radial flow at L1 for a prolonged period of 24-48 hours. They classified the SWD as a subset of non-radial flow events. This study based on observations provided an explanation for the non-radial flow of these events at L1, namely the rapid evolution of the CH-AR pair due to new magnetic flux emergence at the Sun. 

Most of the studies mentioned above focus on understanding various observational aspects of the 11 May 1999 SWD event and propose possible mechanisms for it. \cite{jan:2005,jan_ch_ar:2008} suggested that a "pinched-off" solar wind originating from the Sun can produce extremely low solar wind densities at Earth through excessive expansion in the heliosphere. \cite{rout:2023} proposed that a slow-moving CMPR impedes the propagation of the ambient solar wind behind it, leading to the formation of low-density plasma and the development of non-radial flows. However, these proposed mechanisms remain largely unvalidated, and the special circumstances required for such events have not been systematically investigated.

There has been no comprehensive effort to investigate such an event from a simulation perspective and test the suggested mechanisms. Simulating such extreme and intriguing phenomena can provide valuable insight into their global heliospheric dynamics. In particular, a global three dimensional (3D) magnetohydrodynamics (MHD) simulation would allow us to examine several key aspects, including the large-scale nature of these events, their radial evolution, the specific heliospheric conditions required for their occurrence, and the key parameters that govern their development and propagation.

In the present work, we simulate the 11 May 1999 SWD event in the realistic solar wind environment through global MHD simulations. We first simulate steady-state solar wind conditions in the heliosphere to determine whether conditions required for SWD can be created. We then introduce a transient structure, i.e., a pulse leading to a CMPR, in the MHD simulation domain to mimic the mechanism proposed for such events.  We further study the effect of changing the various parameters of the CMPR on the SWD, i.e., density. In this work, we aim to study, reproduce and investigate the abnormal observations associated with the 11 May 1999 event.

In Section~\ref{sec:data}, we describe the data and methodology employed in this study. It also includes the details of the observational data used to reconstruct the ambient solar wind conditions during the period of interest. In Section~\ref{sec:cmpr_modeling}  we present the modelling of the transient structure used to investigate the conditions necessary for the formation of SWD events. The results of our simulations are presented and discussed in Section~\ref{sec:results}. Finally, in Section~\ref{sec:conl}, we summarize the main findings of this work and present our conclusions.

\section{Simulation Setup}
\label{sec:data}

\subsection{Ambient Solar Wind Modelling}
To model the solar wind velocity profile for 11 May 1999 in the heliosphere,  we adopted the methodology as described in our previous work  \citep{kumar:2020}.  To simulate the ambient solar wind conditions in the heliosphere, we start from photospheric magnetic field observations from Carrington Rotation (CR) 1949. We selected a photospheric synoptic magnetogram for CR1949 obtained from the SOHO/MDI instrument. The resolution of the MDI magnetograms is $3600\times 1440$ (on a cylindrical equal-area projection). In this work, for simplicity, we have reduced the resolution of the MDI synoptic magnetograms to $360\times180$ (on a cylindrical equal-area projection). We compare our simulation results with hourly averaged data observed at L1 from OMNI database.
  
Initially, we extrapolate the coronal magnetic field, using the Potential Field Source Surface \citep[PFSS;][]{sch:1969} model, up to the source surface (SS) height (at 2.5 $R_\odot$) in the corona using pfsspy \citep{pfss:2020}. 
 We then calculate the properties of the open sub-Earth field lines, i.e., the expansion factor ($f_s$) and the minimum angular distance ($\theta_b$) in radians from the nearest coronal hole boundary.  We then estimate the empirical solar wind velocity at the SS using the Wang-Sheeley-Arge (WSA) model given by \cite{Riley:2015}.
\begin{equation}
    v_{sw}^{wsa} (f_s, \theta_b)= v_{slow} + \frac{v_{fast}-v_{slow}}{(1+ f_s)^{\alpha}} \left( \beta- \gamma e^{-(\theta_b /w)^{\delta}} \right)^{3.5}
   \label{ch3_eq:WSA}
\end{equation}
In the above equation, the parameters $v_{\rm slow}$ and $v_{\rm fast}$ correspond to the velocity of the fastest and slowest solar wind stream. $\alpha$, $\beta$, $\gamma$, $\delta$ and $w$ are the tunable parameters of the model. In the present work we used the following default values for the  WSA parameters: $v_{\rm slow} = 250 \text{ km/s}$ and $v_{\rm fast} = 750 \text{ km/s}$, $\beta = 1.0$, $\alpha = 1.5/9$, $w = 0.01$, $\gamma = 1.0$, and $\delta = 1.5$. 

To model the ambient solar wind in the heliosphere, we combine the WSA coronal model for solar wind velocity with the PLUTO MHD code \citep{Mignone:2007}. The present framework requires a complete specification of the inner heliospheric boundary conditions in the $\theta$–$\phi$ sphere at some $R=R_{inner}=0.1 \,AU/21.5\,R_{\odot}$. Here the radial velocity is specified based on the WSA model mapping \citep{kumar:2020}.  Following \cite{Mayank_2022}, we estimate the solar wind velocity profile at 2.5 $R_\odot$ and use the same profile at $R_{inner}$, i.e., at 21.5 $R_\odot$. The inner boundary also rotates relative to the computational domain at the solar rotation period of a CR, i.e., 27.3 days. 

With an aim to incorporate the effects of some of the physical aspects in solar wind extrapolation, we describe a physics-based modeling approach in the heliosphere (from $R_{inner}$ to L1) that involves solving a set of conservative equations using the Godunov scheme-based Eulerian grid code, PLUTO. 
The following set of ideal MHD conservative equations are solved using the finite volume method:
\begin{eqnarray}
        \pdv{\rho}{t} \quad + \quad \nabla \cdot (\rho \textbf{v})\quad = \quad0 \label{eq4}\\
        \pdv{\textbf{m}}{t}  \quad + \quad \nabla \cdot \bigg[\textbf{mv} - \textbf{BB} + \bigg( p + \frac{\textbf{B}^{2}}{2}\bigg)\bigg] \quad = \quad \rho\textbf{g} \label{eq5} \\
        \pdv{\textbf{B}}{t} \quad - \quad \nabla\,\times \,(\textbf{v}\times\textbf{B}) \quad = \quad 0 \label{eq6}\\
        \pdv{E_t}{t} \quad + \quad \nabla \cdot \bigg[\bigg(\frac{\rho \textbf{v}^{2}}{2} + \frac{\gamma p}{\gamma-1} \bigg)\,\textbf{v} + \textbf{B} \times (\textbf{v}\times\textbf{B})\bigg] \quad = \quad\textbf{m.g} \label{eq7}
\end{eqnarray}
    
Here Equation 2, 3 and 5, are mass conservation, momentum conservation, and energy conservation equations respectively. Equation 4 is the induction equation.
These equations are solved in a non-inertial reference frame in which the inner radial boundary co-rotates with the Sun at its rotation rate. For simplicity, the Coriolis and centrifugal forces are neglected, as their effects on the steady-state solar wind structure are relatively small \citep{Pomoell:2018}. Here, $\rho$ denotes the mass density, $\mathbf{v}$ is the plasma velocity, and $\mathbf{m}$ represents the momentum density, defined as $\rho \mathbf{v}$. The magnetic field is given by $\mathbf{B}$, while $p$ corresponds to the isotropic thermal pressure. The gravitational acceleration is denoted by $\mathbf{g}$ and is expressed as $-\frac{GM_{\odot}}{r^2}$. The total energy density is represented by $E_t$, and $\gamma (=5/3)$ is the adiabatic index of the solar wind plasma. The above set of equations is solved in the Stonyhurst Heliographic/Heliocentric Earth Equatorial (HEEQ) coordinate system \citep{th:2006}. To keep computational time reasonable for ensemble runs, we opted for the RK2 time-stepping algorithm, the $2^{nd}$- order TVD linear reconstruction scheme, and the HLLC Riemann solver. To ensure the divergence-free condition, we selected Powell's 8-wave formulation \citep{Powell1994}. 

The computational domain extends from 21.5 $R_\odot$ to  218 $R_\odot$ in the radial direction, from $-60^\circ$ to $60^\circ$ in latitude, and from $0^\circ$ to $360^\circ$ in longitude. At the outer radial boundary and latitudinal direction, outflow boundary conditions are imposed, while periodic boundary conditions are applied in the azimuthal direction. The computational domain is defined in spherical polar coordinates, extending radially from 0.1 AU to 1 AU with 288 grid cells. The azimuthal ($\phi$) and latitudinal directions are resolved using 240 and 80 grid cells, respectively, providing a $1.5^\circ$ resolution in  azimuthal ($\phi$) and latitudinal direction .
Since the boundary condition corresponds to a supersonic inflow, all characteristic waves point outward from the boundary. Consequently, in addition to prescribing the solar wind velocity, it is necessary to specify both the density and pressure at the inner radial boundary.
Following \cite{Pomoell:2018}, the number density ($n$), and pressure are imposed at the inner radial boundary as described below: 
\begin{eqnarray}
    n(r) &=& n_{0} \left(\frac{v_{0}}{v_{r}}\right)^2\\
    P &=& P_0
\end{eqnarray}
Here $P_0$, $n_0$, and $v_0$ are scaling pressure, density and velocity, respectively. Here $P_0$ = 6.6 nPa and $ n_0 = 150$ cm$^{-3}$. The scaling velocity $v_{0}$ is set to be 680 km/s. 

It is important to emphasise the physical significance of Equation 6, which plays a key role in interpreting the results, particularly densities of the steady-state simulations. This equation imposes conservation of momentum flux density, leading to an inverse relationship between velocity and density at the inner boundary \citep{momentum:1983}. This type of flow mimics plasma motion along magnetic flux tubes in a steady-state corona.

We provide the magnetic field boundary conditions for the magnetic field given by \cite{Pomoell:2018}:

\begin{equation}
    B_r = \text{sgn}(B_{\text{corona}}) B_0 \left( \frac{v_r}{v_{\text{0}}} \right)
\end{equation}

\begin{equation}
    B_\phi = -B_r \sin\theta \left( \frac{v_{\text{rot}}}{v_r} \right),
\end{equation}

Here $v_{rot}$ is the rotating speed, given by $R_{inner} \times \omega$, where $\omega$ is the angular speed of the inner boundary. $B_r$ and $B_\phi$ are radial and azimuthal components of B, $B_0$ (450 nT), is scaling magnetic field.  $\text{sgn}(B_{\text{corona}})$ represents the polarity of the magnetic field line at a particular location obtained from PFSS model extrapolation.

\subsection{Modelling of the Compression Region ("The Wall")  in the Heliosphere}
\label{sec:cmpr_modeling}
In addition to simulating the ambient background solar wind represented by the steady-state solution for CR1949, we model a pulse/CMPR associated with a stream interaction region (SIR) in the heliosphere, which is expected to generate a density-depleted region in front of it. \citet{pizo:1989,pizo:1991} suggested that the stream interface of an SIR behaves as a slowly propagating "wall" in the interplanetary medium. Motivated by this interpretation, we represent the slow-moving wall as a time-dependent pulse in density, pressure, and velocity. The pulse is introduced at the inner boundary for a finite duration and is subsequently terminated, allowing us to investigate its evolution and its role in producing SWD events. 

We would like to emphasize that, although we refer to the inserted pulse at the inner boundary as a ``compression region (CMPR)'', two of the three prescribed values of densities and pressures of the inserted pulse are either lower than or approximately equal to the average of corresponding ambient solar wind values in the simulation as mentioned in the upcoming text. We recognise that the compression region associated with an SIR develops progressively as the slow stream propagates through the heliosphere. Therefore, prescribing a fully developed compression region at 0.1~AU is, strictly speaking, not physically realistic. In reality, the compression region in the heliosphere develops naturally from the velocity difference between the slow and fast solar wind streams. Accordingly, our objective is not to prescribe a pre-existing compression region at 0.1 AU, but rather to impose the appropriate velocity conditions of the inserted pulse such that it evolves self-consistently into a compression region during its subsequent heliospheric propagation. Therefore, throughout this manuscript, we use the terms ``compression region'' and ``pulse'' interchangeably. 

It is important to note that this pulse is not a part of the steady-state background solution. Instead, it propagates through the heliosphere, perturbing the otherwise steady-state structure of the domain. The CMPR is introduced as an elliptical time-dependent boundary condition at the inner radial boundary (0.1 AU). In this work, we set the maximum angular widths in the latitudinal ($a$) and longitudinal ($b$) directions at 0.1 AU and make them sinusoidal in time. Specifically, the ambient solar wind values for each quantity $\rho$, $v_r$, $P$ are replaced by constant values of $\rho_{CMPR}$, $v_{CMPR}$, $P_{CMPR}$ for points at r=$R_{inner}$ for which:

\begin{eqnarray}
\frac{\left( \theta - \theta_{\text{CMPR}} \right)^2}{a^2} + \frac{ \left( \varphi - \varphi_{\text{CMPR}} \right)^2}{b^2} < \alpha(t)^2
\end{eqnarray}
where 
\begin{eqnarray}
 \alpha(t)= \sin\left[\frac{\pi}{2} \left(t-t_{onset} \right)/t_{CMPR}     \right] 
\end{eqnarray}
In the equation, $\theta_{CMPR}$ and $\phi_{CMPR}$ are the latitude and longitude of the CMPR $t_{onset}$ is the onset time of CMPR at $R_{inner}$ (0.1AU), and $t_{CMPR}$ is the activation/insertion time period. For the sake of simplicity, we fix $b=2a$, and we characterise the size of the pulse as $a$ in this work. Further, the tilt of the major axis of the ellipse is fixed as $0^\circ$ with the ecliptic plane.

As mentioned in the Introduction section, this event was generated by CH–AR  interactions \citep{jan_ch_ar:2008}. The AR8525 was located near the central meridian at $18^\circ$N, which evolved over a period of approximately one day, resulting in the disappearance of a neighbouring coronal hole. Therefore, in the present work, the location of the inserted CMPR ($\theta_{CMPR},\phi_{CMPR}$) is chosen based on these observations. Accordingly, we adopt $\theta_{CMPR} = 18^\circ$N and $\phi_{CMPR} = 0^\circ$. Further, to investigate an Earth-directed pulse we also consider the case of $\theta_{CMPR} = 0^\circ$N. We are referring this pulse with $\theta_{CMPR} = 0^\circ$ and $\phi_{CMPR} = 0^\circ$ as the Earth-directed pulse in the rest of the manuscript.

It is important to note that, because the coronal hole evolution was inferred from running-difference images covering a relatively long time interval of 8 hrs by \cite{jan_ch_ar:2008}, the exact onset time ($t_{\mathrm{onset}}$) cannot be determined precisely. For simplicity, we estimate $t_{\mathrm{onset}}$ from the time of the first running-difference image and account for the travel time of solar-wind parcel with a speed of 200 km/s (which is the slowest in the ensemble values) from the photosphere to the inner boundary of the simulation domain. Furthermore, we adopt a duration of $t_{\mathrm{CMPR}} = 24$ hr, which is consistent with the approximately one-day timescale of the coronal-hole evolution reported by \cite{jan_ch_ar:2008}. 

It is important to emphasise that our description of the compression region bears close resemblance to the CME cone model \citep{Xie:2004}. Unlike CMEs, compression region cannot be described trivially in the heliosphere. Nevertheless, our motivation for adopting a similar modeling approach stems from the fact that a ``pinched-off'' plasma structure originating from the Sun has been associated with this event \citep{jan_ch_ar:2008}. In such a scenario, the standard/global momentum-flux conservation conditions  enforced by Equation 6 are not strictly applicable within the compression region structure at the inner boundary of the simulation domain. Therefore, both the compression region associated with a `pinched-off' plasma  and CMEs can be treated, in an approximate sense, as detached plasma flows propagating through an otherwise steady-state solar wind background. 

As described above, the insertion time and location of the compression region are prescribed based on observations of the disappearing coronal hole. Owing to the observational constraints on the initial properties of the compression region at the inner boundary, we perform an ensemble of simulations by varying the remaining free parameters of the model as listed in Table~\ref{tab:para}. We define two separate parametric spaces. For both cases, we use the same choices of the parameters, velocity, pulse size, and the median values of pressure and density, as shown in Table~\ref{tab:para}. For Case 1, extreme values of density and pressure are varied linearly around the median values. Since the solar-wind energy density varies non-linearly with velocity and linearly with pressure and density, therefore, for Case 2, we chose extreme values of pressure and density such that the density and pressure scale with the square of the velocity scale, i.e., 4 and 9 times the lowest value. Thus, we perform 162 ($=3\times3\times3\times3\times2$) simulation runs for Case 1 and 144  runs for Case 2, excluding the simulations common to Case 1.


\begin{table}
    \centering
    \begin{tabular}{|c|c|c|}
        \hline
        \textbf{Input Parameters} & \multicolumn{2}{c|}{\textbf{Ensemble  Values}} \\ 
        \cline{2-3}
        & \textbf{Case 1} & \textbf{Case 2} \\ \hline
        
        \textbf{Pressure (nPa)} & 3,\textbf{6},9 & 1.5,\textbf{6(=$4\times 1.5$)},13.5(=$9 \times 1.5$) \\ \hline
        \textbf{Density (particles $cm^{-3}$)} & 600,\textbf{800},1000 & 200,\textbf{800(=$4\times 200$)},1800=($9\times 200$)  \\ \hline
          \boldmath{\textbf{Velocity (km/s)}} & \multicolumn{2}{c|}{200,400,600} \\ \hline
        
        \boldmath{\textbf{$a$ ($^\circ$)}} & \multicolumn{2}{c|}{20,40,60} \\ \hline
        \boldmath{$t_{onset}$} & \multicolumn{2}{c|}{\textcolor{red}{6 May 19:08 UT (from observations)}} \\ \hline
        \boldmath{$t_{CMPR}$} & \multicolumn{2}{c|}{\textcolor{red}{24 hours (from observations)}} \\ \hline
        \boldmath{$\theta_{CMPR}$} & \multicolumn{2}{c|}{\textcolor{red}{$18^\circ$N (from observations)} and \boldmath{$0^\circ$}} \\ \hline
        \boldmath{$\phi_{CMPR}$} & \multicolumn{2}{c|}{\textcolor{red}{$0^\circ$ (from observations)}} \\ \hline
        
    \end{tabular}
    \caption{Ensemble of CMPR parameters considered in the work. In this table, values shown in red represent the constant values based on observations for each ensemble run.}
    \label{tab:para}
\end{table}

\section{Simulation Results}
\label{sec:results}
In this section, we discuss the results of our simulations and compare them with the observations at L1. In Section \ref{sec:results_std} we discuss our results at L1 corresponding to steady-state simulation, i.e., without compression region/pulse, at L1. In Section \ref{sec:sec_results_cmpr}, we discuss the results corresponding to compression region insertion at L1. 
\subsection{Steady State Run (Without Compression Region)}
\label{sec:results_std}
\begin{figure}
    \centering
    \includegraphics[width=0.9\linewidth]{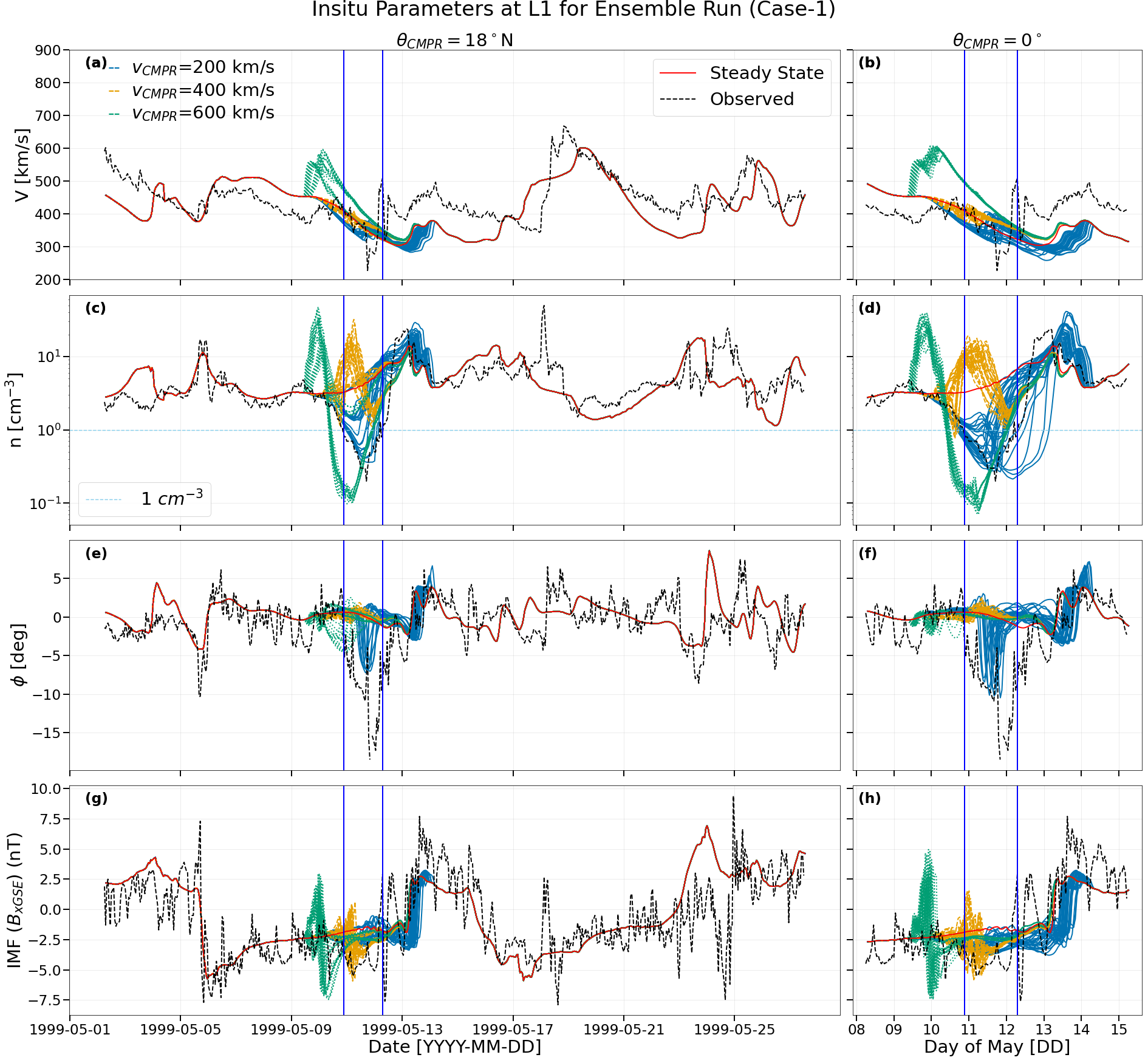}
    \caption{Effect of varying speed of the inserted compression region (CMPR) at the inner boundary on the solar wind parameters at L1.  It shows  hourly averaged data (black dashed curves) and simulation results at L1 of the solar wind bulk velocity, density, flow angle and $B_{xGSE}$  component of the IMF, from top to bottom, respectively. Solid red colour curves show the output corresponding to the steady state run. Two vertical lines in each panel mark the interval when the observed solar wind density by the red curve at L1 falls below 1 $cm^{-3}$.  }
    \label{fig:fig_v_vr_b}
\end{figure}

Figure \ref{fig:fig_v_vr_b} shows the results corresponding to the ensemble runs of the simulation (for Case 1) of the compression region and the steady state run without compression region insertion (solid red curve). It shows the observed and simulated solar wind parameters at L1: bulk velocity, density, flow angle and radial component of the IMF, from top to bottom panels, respectively, during CR1949.
In this figure, the ensemble results curves (except the steady-state solid red curve) are colour-coded by the velocity of the inserted pulse at the inner boundary. Curves with the same colour correspond to different combinations of the remaining parameters listed in Table~\ref{tab:para}. It should be noted that the results for the Earth-directed pulse ($\theta_{\rm CMPR}=0^\circ$; right panel) and the off-equatorial pulse ($\theta_{\rm CMPR}=18^\circ$N; left panel) are presented separately. For the Earth-directed case, only the interval around the 11 May 1999 event is shown, since the simulation results before and after this period are identical to those for the $\theta_{\rm CMPR}=18^\circ$N case presented in the left panel.

The two vertical lines mark the interval during which the solar wind nearly vanished at L1, with the observed proton density dropping below $1~\mathrm{cm^{-3}}$. This region here is referred to as the "density depletion region (DDR)". We would like to clarify that we use the term DDR to refer to the spatial/temporal region of decreased density anywhere in heliosphere, whereas SWD refers to the phenomenon of solar wind disappearance at L1. During the DDR, a clear discrepancy is noted between the simulated and observed densities for steady state curve. This mismatch arises from the boundary condition imposed at the inner boundary through equation 6. The adopted formulation for the ambient solar wind assumes a constant momentum flux density at inner boundary, leading to an inverse relationship between density and velocity, as also noted in the in situ observations in the heliosphere in the ambient solar wind \citep{momentum:1983}. Consequently, it imposes a lower limit on the solar wind density at the inner boundary, preventing the model from reproducing the extremely low density values observed at L1 during the disappearance event marked by the two vertical lines. It is also important to note that this inverse correlation is not seen during the density depletion interval in the observations. Density and velocity both decreased during this interval, suggesting that the solar wind flow is not from a steady-state, constant mass flux flow, as assumed in the simulations and at the inner boundary of the simulation domain. 

The above observation suggests that the interval of SWD might have been produced by a transient structure in the heliosphere or by its interaction with the ambient solar wind. Although previous studies have suggested that the density depletion might have been created by the over-expansion of a slow "pinched off" solar wind \citep{jan:2005,jan_comp:2008,jan_ch_ar:2008}, for the sake of completeness, we  investigate both slow and fast transients solar wind structures in this case. It has been reported that fast transients in the heliosphere can also create the low-density trailing solar wind in the heliosphere \citep{rich:2000}. Therefore simulations were conducted for both fast and slow pulses to rule out such a possibility for this event. 

\subsection{Simulation with Compression Region For Case 1}
\label{sec:sec_results_cmpr}
In this section, we present the results of the simulations, with the CMPR inserted at the inner boundary. In this section, we primarily discuss the results obtained using the Case 1 parameter space. The results corresponding to the Case 2 parameter space are discussed in Section~\ref{sec:case2}. In Section \ref{sec:res_cmpr_vel}, we investigate how the input velocity of the compression region prescribed at the inner boundary influences its output at L1. Sections~\ref{sec:res_cmpr_rest}  discusses the influence of the remaining compression region input parameters on the simulated signatures at L1. In addition, we investigate another key feature of this event the highly non-radial solar wind flow observed at L1 and examine how different input parameters affect the simulated flow angle. In the OMNI database the flow angle is defined as $tan^{-1}({V_{yGSE}/V_{xGSE}}$), where $V_{yGSE}$ and $V_{xGSE}$ are the solar wind velocity component in the Geocentric Solar Ecliptic (GSE) coordinates. In the ecliptic plane of the simulation, i.e., in HEEQ coordinate system ($\theta ,\phi = 0^\circ$), we can approximate these components as $V_{x GSE}=-V_{r HEEQ}$ and $V_{y GSE}=-V_{\phi HEEQ}$.  In Section~\ref{sec:res_cmpr_helio}  we examine the effect of the compression region insertion velocity on its radial evolution. In Section \ref{sec:res_cmpr_rd}, we examine the heliospheric evolution of the pulse through a case study of one of the ensemble simulations.  \\
\subsubsection{Effect of Velocity of the inserted pulse on the simulated solar wind output at L1}
\label{sec:res_cmpr_vel}
As discussed in Section \ref{sec:results_std}, the steady state run shows a good match between the observed and simulated values only before and after the density-depletion region (Figure \ref{fig:fig_v_vr_b}). It is the ensemble run curves in Figure \ref{fig:fig_v_vr_b} that successfully reproduce the densities in the DDR. The figure clearly demonstrates that the velocity of the inserted pulse is the primary factor determining whether a density depletion is observed at L1. Variations in the other parameters have a relatively minor influence on the occurrence of the density depletion. Similar results were obtained for the case of the Earth-directed pulse.

In Figure \ref{fig:fig_v_vr_b}, for both $v_{\mathrm{CMPR}} = 600~km/s$ and $v_{\mathrm{CMPR}} = 200~km/s$, a density depletion interval is observed at L1. However, the two cases exhibit distinct characteristics. For $v_{\mathrm{CMPR}} = 600~km/s$, a pronounced density enhancement precedes ($\approx 10-90\,cm^{-3}$) the arrival of the density depletion at L1. In contrast, for the low-speed (200~km/s) cases,  however a density enhancement is observed following the depletion interval as compared to the steady state case (red curve). Furthermore, there is no density enhancement before the density depletion interval for slow pulse of 200 km/s.  This behaviour arises because a high-speed pulse generates a shock ahead of it, leading to plasma compression and pile-up in front of the pulse, whereas such compression is weaker or absent for lower-speed pulses, i.e, $v_{\mathrm{CMPR}} =$400 and 200~km/s. Instead, for a very low velocity pulse, a compression region was being created by plasma pushed from its back by a faster solar wind.


\subsubsection{Effect of Inserted Density, Pressure and the Size of the Pulse on the Simulated Output at L1}
\label{sec:res_cmpr_rest}
\begin{figure}
    \centering
    \includegraphics[width=\linewidth]{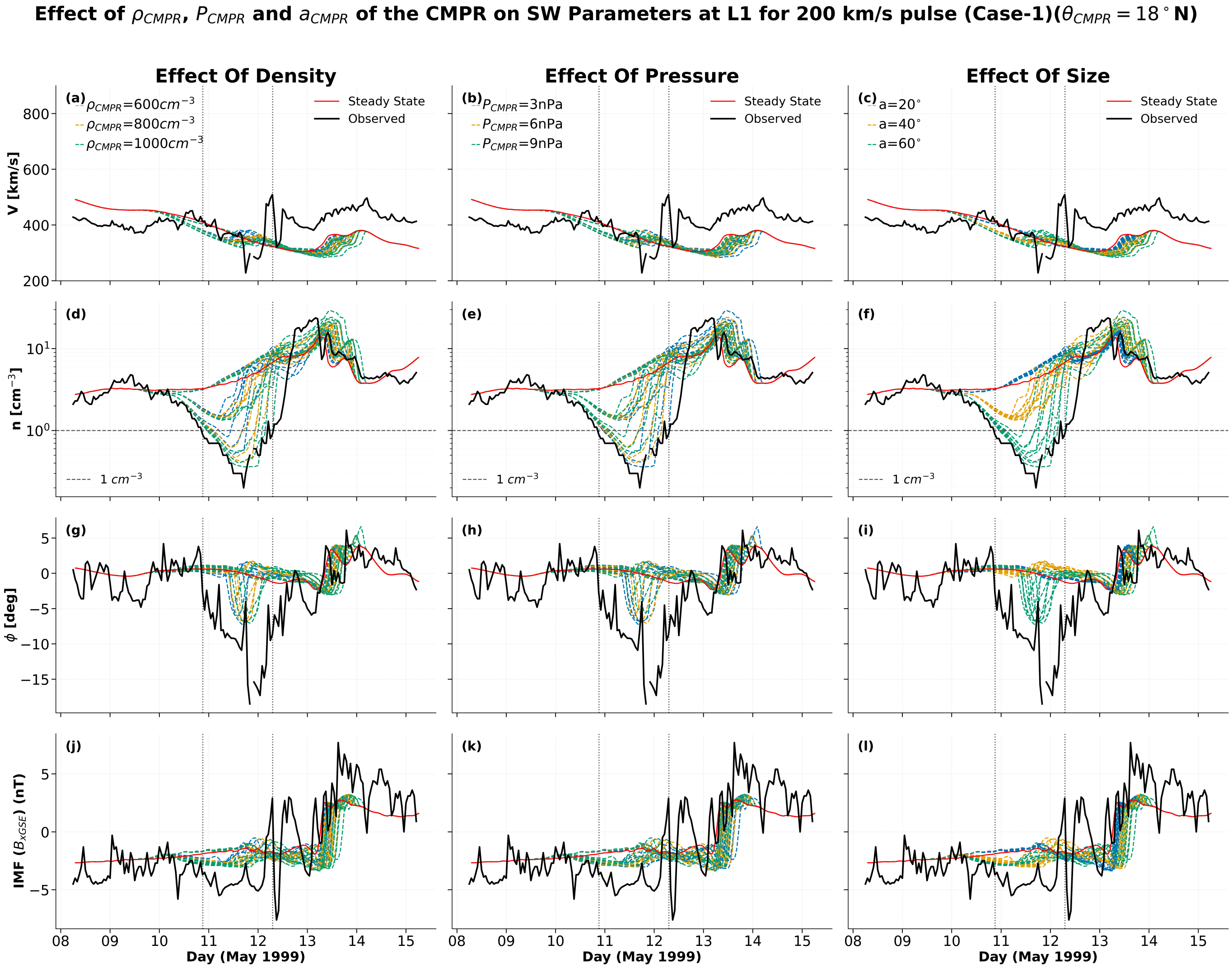}
    \caption{Effect of inserted density, pressure and size of the 200~km/s CMPR inserted at $18^\circ$N, at the inner boundary on the solar wind parameters at L1. It shows the bulk velocity, density, flow angle and $B_{xGSE}$ component of the IMF, from top to bottom respectively. Red colour curves show the output corresponding to the steady state run. Black vertical lines mark the interval when the observed solar wind density at L1 falls below 1 $cm^{-3}$.}
    \label{fig:fig_re_b}
\end{figure}

\begin{figure}
    \centering
    \includegraphics[width=\linewidth]{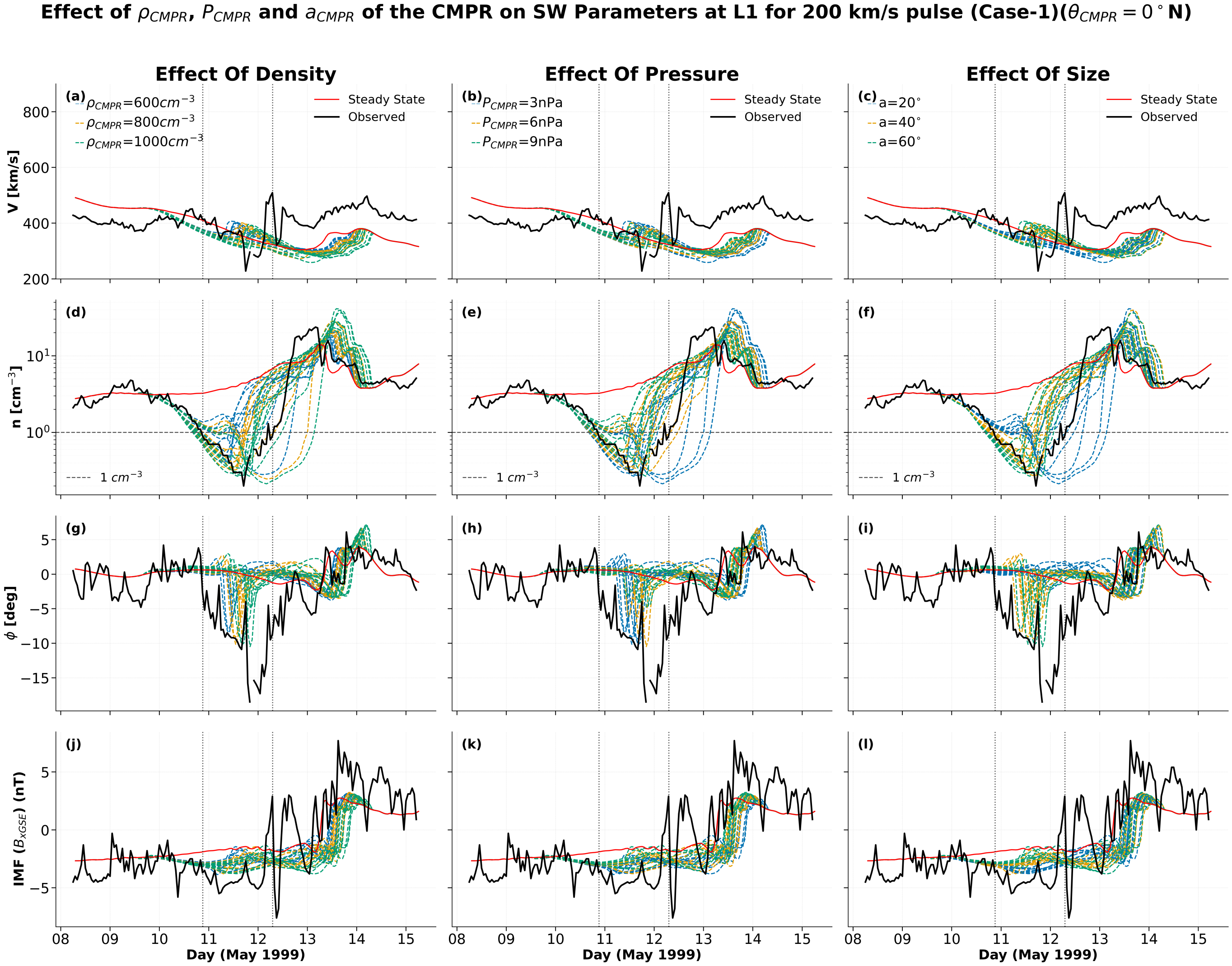}
    \caption{Effect of inserted density, pressure and size of the 200~km/s compression region (CMPR) inserted along the Sun-Earth line ($\theta_{CMPR}=0^\circ$ and $\phi_{CMPR}=0^\circ$) at the inner boundary on the solar wind parameters at L1. It shows the bulk velocity, density, flow angle and $B_{xGSE}$ component of the IMF, from top to bottom respectively. Red colour curves show the output corresponding to the steady state run. Black vertical lines mark the interval when the observed solar wind density at L1 falls below 1 $cm^{-3}$.}
    \label{fig:rest_lat0}
\end{figure}

In the previous section, we found that the velocity of the inserted pulse is the primary parameter determining whether a DDR is observed at L1 for Case 1. 
In this section, we examine the influence of the remaining parameters within the ensemble for both the cases of $\theta_{\rm CMPR}$, .i.e, Earth-directed and at $18^\circ$N. To isolate their effects, the pulse velocity is held fixed for all simulations. We adopt $v_{\mathrm{CMPR}} = 200$ km/s, as the DDR produced by this case is consistent with the observed solar-wind disappearance event at L1. To study the effect of other parameters, we chose the colour of ensemble results in Figure \ref{fig:fig_v_vr_b} according to the values of other inserted parameters (density, pressure and size) of the pulse as shown in Figure \ref{fig:fig_re_b} and Figure \ref{fig:rest_lat0}. In these plots, values of the inserted density, pressure and size increase from blue to orange to green colour in each panel. We would like to highlight that, for each value of insertion latitude, we obtain 27 different combinations of simulation results for $v_{\mathrm{CMPR}} = 200$ km/s. Representing each combination individually using a distinct colour and label would be impractical. To address this, we adopt a colour-coded representation that enables readers to identify the results corresponding to any specific combination of parameters in Figures~\ref{fig:fig_re_b} and~\ref{fig:rest_lat0}.
For example, consider the results corresponding to $\rho_{\mathrm{CMPR}}=600~\mathrm{cm^{-3}}$, $P_{\mathrm{CMPR}}=6~\mathrm{nPa}$, and $a=20^\circ$. The corresponding curve can be identified by simultaneously matching the colours associated with each parameter across the three panels of Figures~\ref{fig:fig_re_b} and~\ref{fig:rest_lat0}. Specifically, the curve is blue in the left and right panels and orange in the middle panel. This combination of colours uniquely identifies a single curve among the 27 curves plotted in these figures.

In this section, we investigate another key characteristic of solar-wind disappearance events: the flow angle, which has been defined in Section \ref{sec:results}. During the observed event, the flow angle decreased to approximately $-20^\circ$, compared to the typical range of $\pm 5^\circ$, for ambient solar wind \citep{rout:2023}. Therefore, in addition to the density depletion, we assess whether the simulations can reproduce these anomalous flow-angle variations and discuss how they depend on the model parameters. Here, we also compare the two cases of the inserted latitudes of the pulse, i.e., $0^\circ$ (Earth-directed) and $18^\circ$N.

From Figure~\ref{fig:fig_re_b} and Figure~\ref{fig:rest_lat0} we note the following points:

\begin{enumerate}
 \item The density of the inserted pulse at the inner boundary affects both the arrival time and the observed density within the DDR. In general, a higher inserted pulse density results in a later arrival of the associated density enhancement following the DDR at L1, as shown by the panels \textbf{(d)} of the Figures \ref{fig:fig_re_b} and \ref{fig:rest_lat0}. The actual arrival time of the DDR itself seems to be independent of the inserted density. Interestingly, the minimum density observed within the DDR is inversely related to the inserted pulse density; that is, denser pulses at the inner boundary produce lower densities within the DDR at L1 for constant value of pressure and size of the pulse.  This behavior can be understood by considering the inserted pulse as a barrier that blocks the faster solar wind flowing behind it. The higher the pulse density, the more effectively it obstructs the trailing solar wind flow. As a result, the solar wind ahead of the pulse expands more strongly, leading to a deeper DDR. This finding is particularly important because it demonstrates that the DDR in the simulation is not formed by the overexpansion of the inserted pulse itself. Instead, it results from the overexpansion of the relatively fast ambient solar wind ahead of the pulse, which occurs when the slow, dense pulse blocks the incoming solar wind supply.  Because of the similar reason the DDR arrival time appears to be independent of the inserted densities at the the boundary as it is the ambient solar wind itself which is getting rarefied at L1 not the inserted pules at the inner boundary.
\item The size of the inserted pulse plays a key role in determining the observed properties of the DDR. For the case when the pulse is centered at $18^\circ$N, our simulation results shows that a DDR is barely detectable at L1 (located near $0^\circ$ latitude) when the latitudinal half-width of the pulse is $20^\circ$,  as shown in the  Figure \ref{fig:fig_re_b}\textbf{(f)}. However, DDR signatures are still observed at higher latitudes within the simulation domain (as shown discussed in Section \ref{sec:res_cmpr_helio}). When the latitudinal half-width is increased to $40^\circ$, density depletion starts to appear at L1 for the pulse centered at $18^\circ$N. Furthermore, the observed flow-angle become negative only for the $60^\circ$ size of the inserted pulse as shown in the Figure \ref{fig:fig_re_b}\textbf{(i)}. 
We would like to note that for this case, at first glance, this pulse size ($60^\circ$) may appear unrealistically large. However, our results  of the size of the pulse reflect the angular size of the pulse centered at $18^\circ$ latitude to effectively block the flow along the Sun-Earth line ($0^\circ$). We would also like to mention that $\theta_{CMPR}=18^\circ$N was chosen solely to be consistent with previous studies \citep{jan:2005,jan_comp:2008,jan_ch_ar:2008}. However the associated coronal hole can expand to the equator as well. Therefore, we could in fact achieve results similar to the pulse size of $60^\circ$ for $\theta_{CMPR}=18^\circ N$ with smaller pulse sizes for Earth-directed pulse, i.e., $40^\circ$. In fact this was the case when we inserted the pulse along the Sun-Earth line as shown in Figure \ref{fig:rest_lat0}. Furthermore, the simulated flow angle at L1 for Earth-directed pulse decreased to approximately $-10^\circ$ (Figure \ref{fig:rest_lat0}), substantially closer to the observed value of $\sim-20^\circ$ than in the simulation with the pulse inserted at $18^\circ$N (Figure \ref{fig:fig_re_b}). In addition, the simulated density depletion became significantly deeper, reaching a minimum value of $\sim0.1~\mathrm{cm^{-3}}$, in close agreement with the observations.

It is also important to note that a $20^\circ$ pulse centered along the Sun--Earth line (Figure~\ref{fig:rest_lat0}) is more effective in producing a DDR and non-radial flow at L1 than a $40^\circ$ pulse centered at $18^\circ$N (Figure~\ref{fig:fig_re_b}). This is because the inserted pulse has an ellipsoidal three-dimensional geometry, with its maximum extent aligned along the direction of propagation of the pulse. Given the fact that the activation time ($t_{CMPR}$) is constant for each case, an Earth-directed pulse despite having smaller size (in $\theta -\phi$ plane) will be a thicker "wall" along the Sun-Earth line, resulting in a stronger interaction with the ambient solar wind and a more pronounced DDR at L1 as compared to a pulse centered at $18^\circ N$. 

\item We found that the pressure of the inserted CMPR within the range of our ensemble, i.e., 3, 6, and 9 nPa Case 1, does not significantly affect the characteristics of the DDR at L1. However, we note that in Figure \ref{fig:fig_re_b}\textbf{(e)} and \ref{fig:rest_lat0}\textbf{(e)} most of the time DDR having lowest dip in density has lower pressure. 

\item As discussed above the insertion latitude of the pulse has a significant impact on the formation of the DDR at L1. When the pulse is inserted along the Sun--Earth line, it produces a stronger density depletion and a larger flow-angle deflection than the corresponding case with the pulse centred at $18^\circ$N as shown in the Figure \ref{fig:fig_v_vr_b}, Figure \ref{fig:fig_re_b} and Figure \ref{fig:rest_lat0}. This result is expected, as an Earth-directed pulse blocks the solar wind flow along the Sun--Earth line more effectively than a pulse propagating at $18^\circ$N.

\end{enumerate}

Finally, we would like to emphasis that the insertion time ($t_{onset}$)  of the pulse plays a crucial role in determining the characteristics of the DDR observed at L1. Due to solar rotation, the insertion time of the pulse in the simulation dictates the ambient solar wind environment through which the pulse propagates and, consequently, the nature of its interaction with the surrounding solar wind. Our simulations (not presented in this work) indicate that the insertion time of the pulse can significantly influence the resulting density depletion at L1. For example, when a similar pulse is inserted earlier or later, causing it to propagate through an adjacent slow solar wind stream, the minimum value of density attained in the DDR is considerably higher than in the present case.

\begin{figure}
    \centering
    \includegraphics[width=\linewidth]{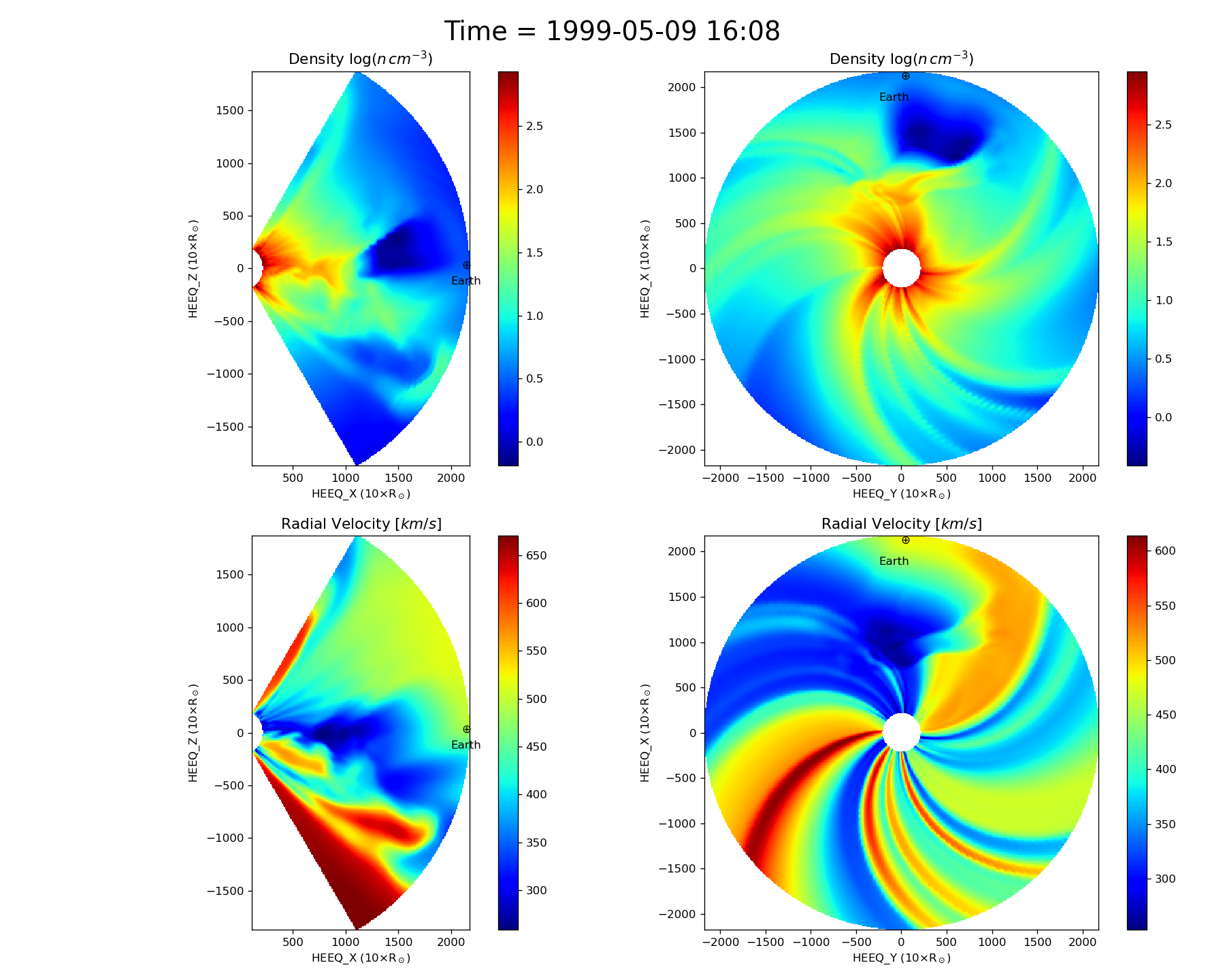}
    \caption{A snapshot of the heliospheric density and radial velocity profiles for the $v_{\mathrm{CMPR}} = 200~km/s$ case. The top-left and top-right panels show the density distributions in the meridional and ecliptic planes, respectively. The bottom-left and bottom-right panels present the corresponding radial velocity distributions in the meridional and ecliptic planes, respectively. A movie of the figure is also provided in the supplementary material.}
 
    \label{fig:fig_200_helio}
\end{figure}

\begin{figure}
    \centering
    \includegraphics[width=\linewidth]{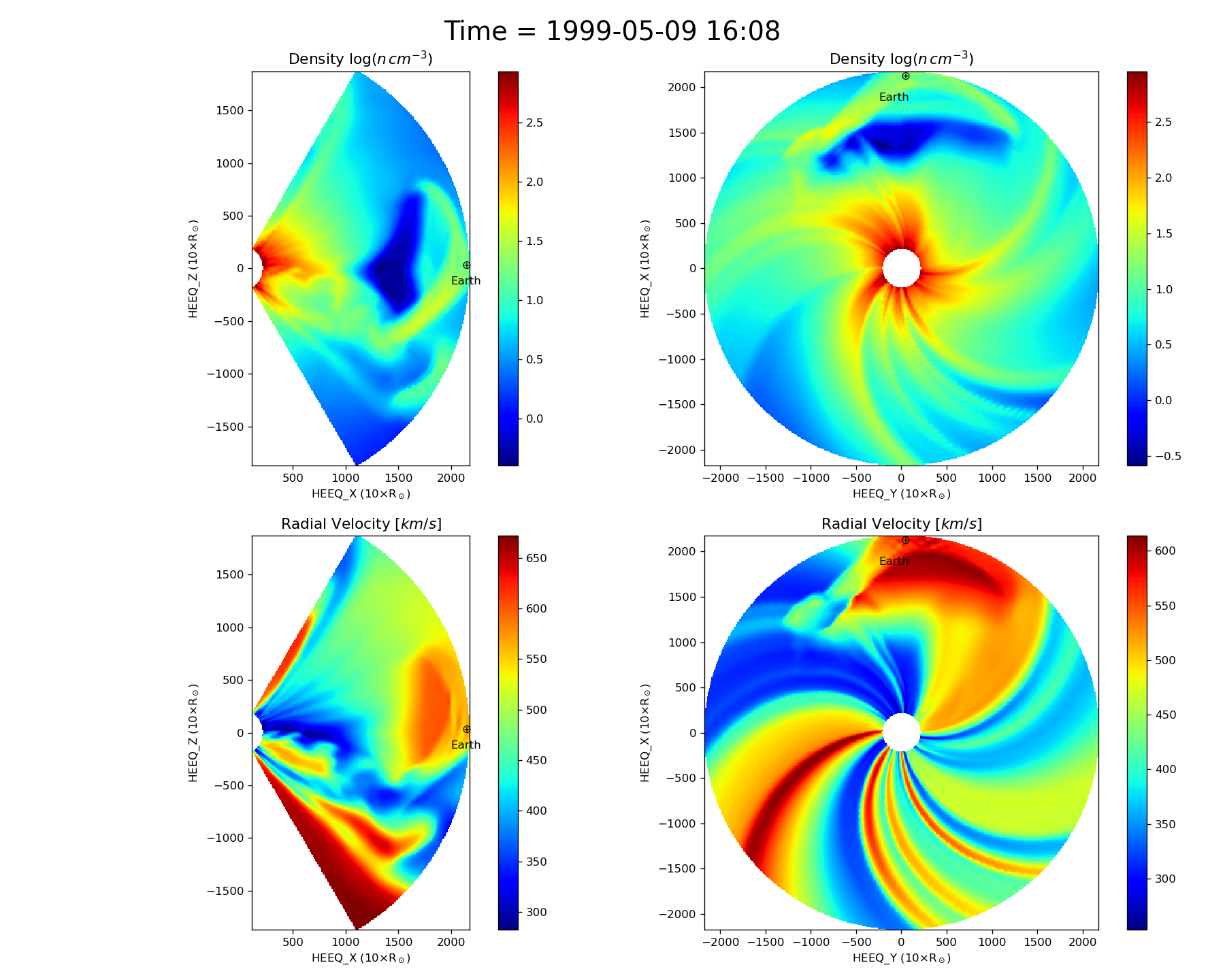}
    \caption{Similar to the Figure \ref{fig:fig_200_helio} for the $v_{\mathrm{CMPR}} = 600~km/s$ case. A movie of the figure is also provided in the supplementary material. }
    \label{fig:fig_600_helio}
\end{figure}

\begin{figure}
    \centering
    \includegraphics[width=0.9\linewidth]{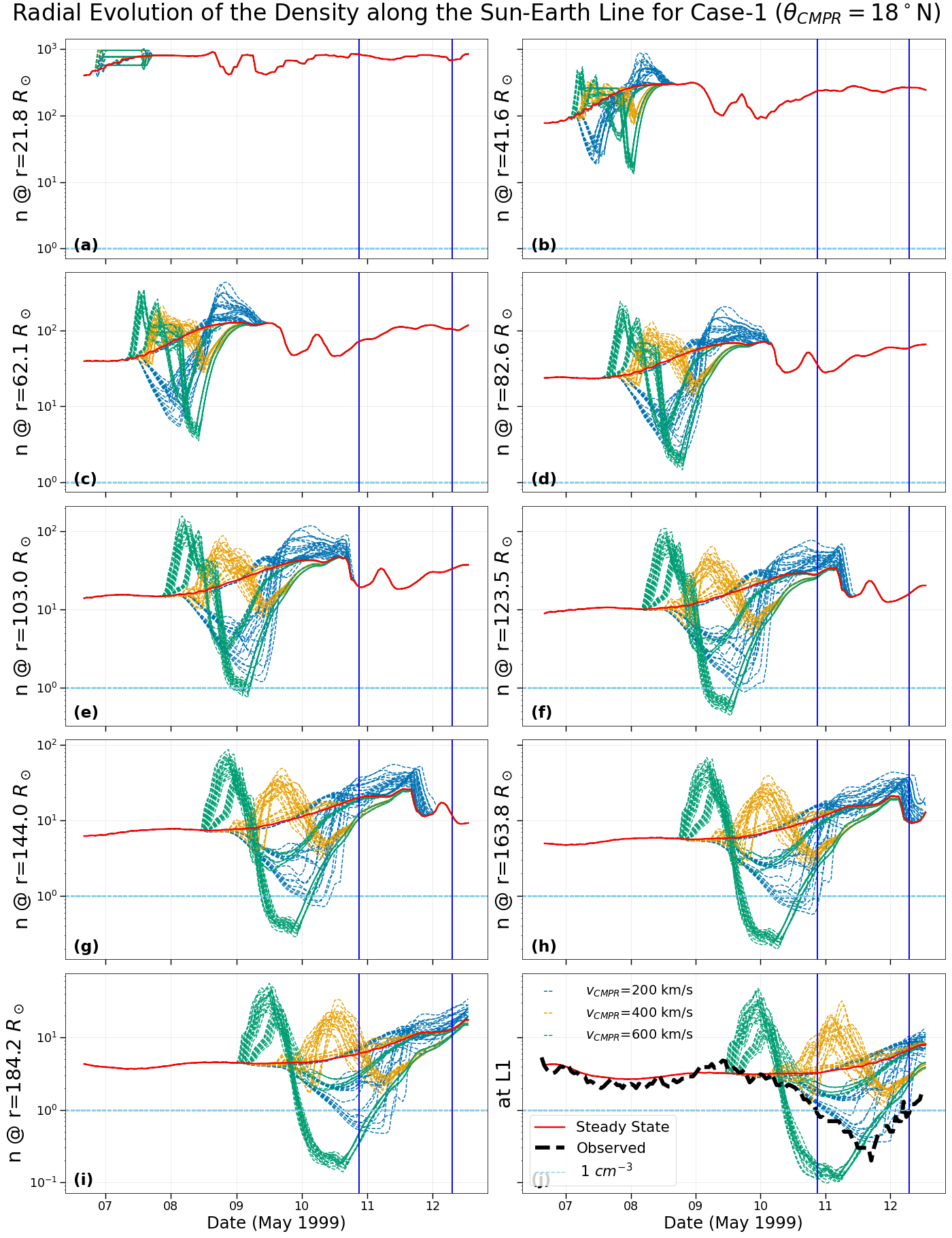}
    \caption{Radial evolution of the density profile along the Sun--Earth line for 200~km/s compression region. Each panel shows the radial density profile at a different heliocentric distance, with consecutive profiles separated by $ \approx 20.47~R_\odot$ along the Sun--Earth line. The last panel also includes the observed density profile at L1 (shown by the dashed black curve) for comparison.
 }
    \label{fig:fig_rd_vr}
\end{figure}

\subsubsection{Evolution of Heliospheric Density Profile: Global Scenario}
\label{sec:res_cmpr_helio}

We examined the global evolution of the structure in the heliosphere for the two extreme cases of the velocity of pulse insertions, as shown in Figure \ref{fig:fig_200_helio} and Figure \ref{fig:fig_600_helio}.  Movies of the Figure \ref{fig:fig_200_helio} \footnote{\url{https://drive.google.com/file/d/1Ye-CutF6uYPHLO2vaVqOjOXYd1IhY_bj/view?usp=sharing}} and Figure \ref{fig:fig_600_helio}   \footnote{\url{https://drive.google.com/file/d/11JKQ6tuJkSnFlbl4rPwHvdcBHopTFsnK/view?usp=sharing}} are also provided in the supplementary material.

Figure \ref{fig:fig_200_helio} shows the case of $v_{\mathrm{CMPR}} = 200~km/s$, $\rho_{CMPR}=800~cm^{-3}$ and  $P_{CMPR}=6nPa$ for an Earth-directed pulse of size $20^\circ$. Figure \ref{fig:fig_600_helio} shows the case of $v_{\mathrm{CMPR}} = 600~km/s$, $\rho_{CMPR}=800~cm^{-3}$ and  $P_{CMPR}=6nPa$ for the same pulse size as that considered for $v_{\mathrm{CMPR}} = 200~\mathrm{km,s^{-1}}$.
As can be seen, the slow compression region pulse (200 km/s) develops a shock behind the evolving structure, whereas a shock forms ahead of the fast compression region/pulse (600 km/s, as shown in Figure \ref{fig:fig_600_helio}). Another noteworthy feature is that pulses of same sizes propagate through ambient solar wind streams with relatively different speeds, i.e.,  a faster (red) and a slower (blue) background solar wind, however, DDR with distinct morphologies are formed in Figure~\ref{fig:fig_200_helio} and Figure~\ref{fig:fig_600_helio}.

Two important differences should be highlighted here. First, the spatial extent of the DDR associated with the slow compression region/pulse, i.e., 200 km/s, is larger in the relatively faster ambient solar wind (red region) than in the slower ambient solar wind as shown in Figure~\ref{fig:fig_200_helio}. In contrast, the opposite behavior is observed  for the fast pulse of 600 km/s as shown in Figure~\ref{fig:fig_600_helio}.


The overall size in the radial direction of the DDR differs significantly between the two cases, reflecting the different interactions between the propagating pulse and the surrounding solar wind environment. This is also reflected in the time series of the DDR profile observed at L1. DDR associated with a fast pulse is steeper and smaller as compared to the DDR associated with a slow pulse, which matches better with the observed profile of the density disappearance at L1, as shown in Figure \ref{fig:fig_v_vr_b}.

\subsubsection{Radial Evolution of the Density Profile Along the Sun-Earth Line}
\label{sec:res_cmpr_rd}
 Figures ~\ref{fig:fig_rd_vr} illustrates the radial evolution of the density profile along the Sun-Earth line for an ensemble of compression region simulations inserted along $18^\circ$N. The three colour groups correspond to different compression region/pulse velocities ($v_{CMPR}=200$, 400, and 600 km/s), while curves of the same colour represent different combinations of the remaining CMPR parameters for Case 1. Panels~\textbf{(a)} to ~\textbf{(i)} are arranged at heliocentric distances separated by $20.35~R_\odot$, allowing the evolution of the density structure during its propagation to be followed continuously. Final panel shows the density profile at L1 along with the observed density profile.

In Figure~\ref{fig:fig_rd_vr} (panel~\textbf{(a)}), three nearly horizontal curves near the inner boundary correspond to three different prescribed density values in the ensemble (Case 1 in Table:\ref{tab:para}). As the pulse propagates outward from 21.8 $R_\odot$ to L1 as shown in panels \textbf{(a)} to \textbf{(j)}, the density structure gradually evolves into distinct regions: a high-density part of the inserted pulse and a rarefaction region. It is clearly visible that the rarefaction region evolves behind the fast pulse at 600 km/s and ahead of the slow pulse of 200 km/s. The rarefaction regions continuously broaden with increasing heliocentric distance, while their minimum densities decrease, as the pulse travels to larger distances in the heliosphere indicating that the low-density cavity develops progressively during propagation rather than being present initially. This is also evident globally in the heliosphhere in movies of the Figures \ref{fig:fig_200_helio} and \ref{fig:fig_600_helio}.

The three velocity groups, shown by three different-coloured dashed curves, remain well separated throughout propagation, demonstrating that the pulse velocity is the dominant parameter controlling the density evolution. The $v_{CMPR}=200$ km/s and $v_{CMPR}=600$ km/s cases (purple and maroon curves) produce the density depletion.  Within each velocity group variations of other parameters introduce only a modest spread in the density evolution compared to the clear separation between the three velocity groups. 


Panel \textbf{(j)} compares the simulated density profiles at L1 with the observed density from the OMNI database (red dashed curve). Among all the ensembles, the $v_{\rm CMPR}=200$ km/s simulations reproduce both the timing and magnitude of the observed SWD event most successfully. The $v_{\rm CMPR}=400$ km/s cases produce negligible density reductions, while the $v_{\rm CMPR}=600$ km/s cases generate a sufficiently deep low-density region, however its profile is very different the observed density profile, i.e., it is much steeper as compared to the observed profile. Moreover, the simulation results for fast pulse also lead to a shock, before the DDR arrives at L1, which is absent in the actual observations.

It is worth noting that the three selected values of the inserted pulse density were chosen to span the ambient solar wind density at the inner boundary. Specifically, $600\,\mathrm{cm^{-3}}$, is lower than the ambient density, $800\,\mathrm{cm^{-3}}$ is approximately equal to the ambient density, and $1000\,\mathrm{cm^{-3}}$ is higher than the ambient density. Nevertheless, all three density values could produce a DDR at L1, provided the remaining pulse parameters were appropriately chosen.
Similar results were found for the Earth-directed pulse. In summary, we conclude that the DDR was created by a slow pulse, i.e., 200 km/s, which is consistent with the observations. 

Overall, it demonstrates that the SWD event is not solely due to the radial expansion of the inserted pulse. Instead, the rarefaction develops in the ambient solar wind itself because the slow-moving pulse obstructs the fast ambient solar wind flowing behind it. 
  
\subsection{Discussion and Results for Case 2}
\label{sec:case2}

\begin{figure}
    \centering
    \includegraphics[width=0.9\linewidth]{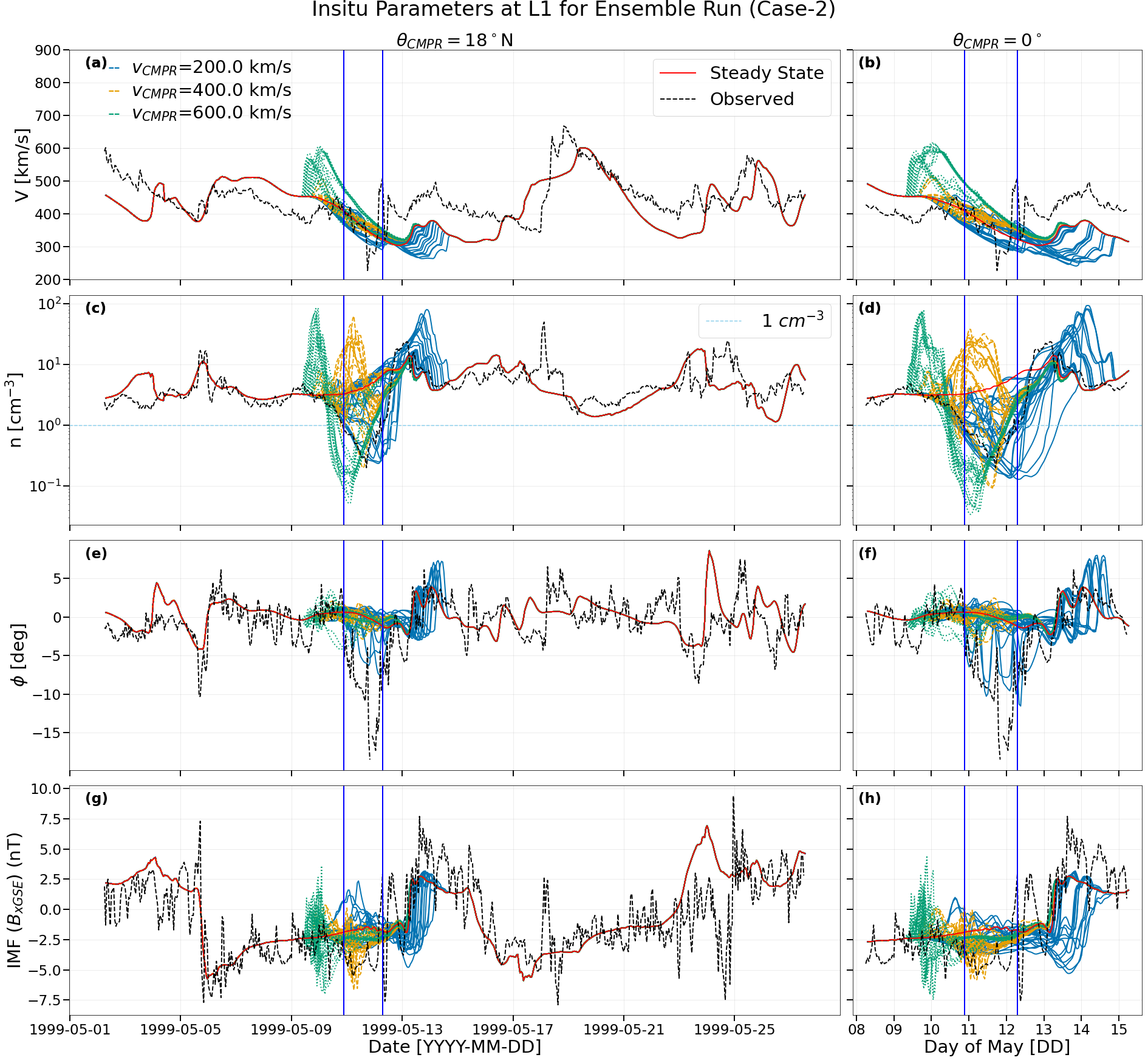}
    \caption{Similar to Figure\ref{fig:fig_v_vr_b}, for Case 2 }
    \label{fig:fig_v_vr_b1}
\end{figure}

The results discussed for Case 1 in the Section \ref{sec:sec_results_cmpr} can be understood by considering the inserted pulse as a barrier that obstructs the faster solar wind flowing behind it. We found that higher density, lower velocity, and larger spatial extent of the pulse are associated with a greater degree of obstruction of the trailing solar-wind flow, as discussed in Section~\ref{sec:res_cmpr_rest}.  Consequently, the ambient solar wind ahead of the pulse undergoes stronger expansion, resulting in an enhanced DDR. This finding is particularly important because it demonstrates that, for the Case 1 parameter space, the simulated DDR is not caused by the overexpansion of the inserted pulse itself. Instead, it results from the overexpansion of the ambient solar wind ahead of the pulse due to the impediment of the incoming solar-wind supply. 

The results for Case 2 remain broadly consistent with those obtained for Case 1 at velocities of 200 and 600 km/s as shown in Figure \ref{fig:fig_v_vr_b1}. For the pulse velocity 200 km/s, the dependence of the simulated L1 parameters on the inserted pressure and density values also remains valid as for Case 1 mentioned in the Section \ref{sec:res_cmpr_rest}. Therefore, in Case 2, further reducing the density of the inserted pulse weakened the DDR at L1 for the 200 km/s pulse, as indicated by some of the ensemble results shown in Figure \ref{fig:fig_v_vr_b1}.
 
\begin{figure}
    \centering
    \includegraphics[width=\linewidth]{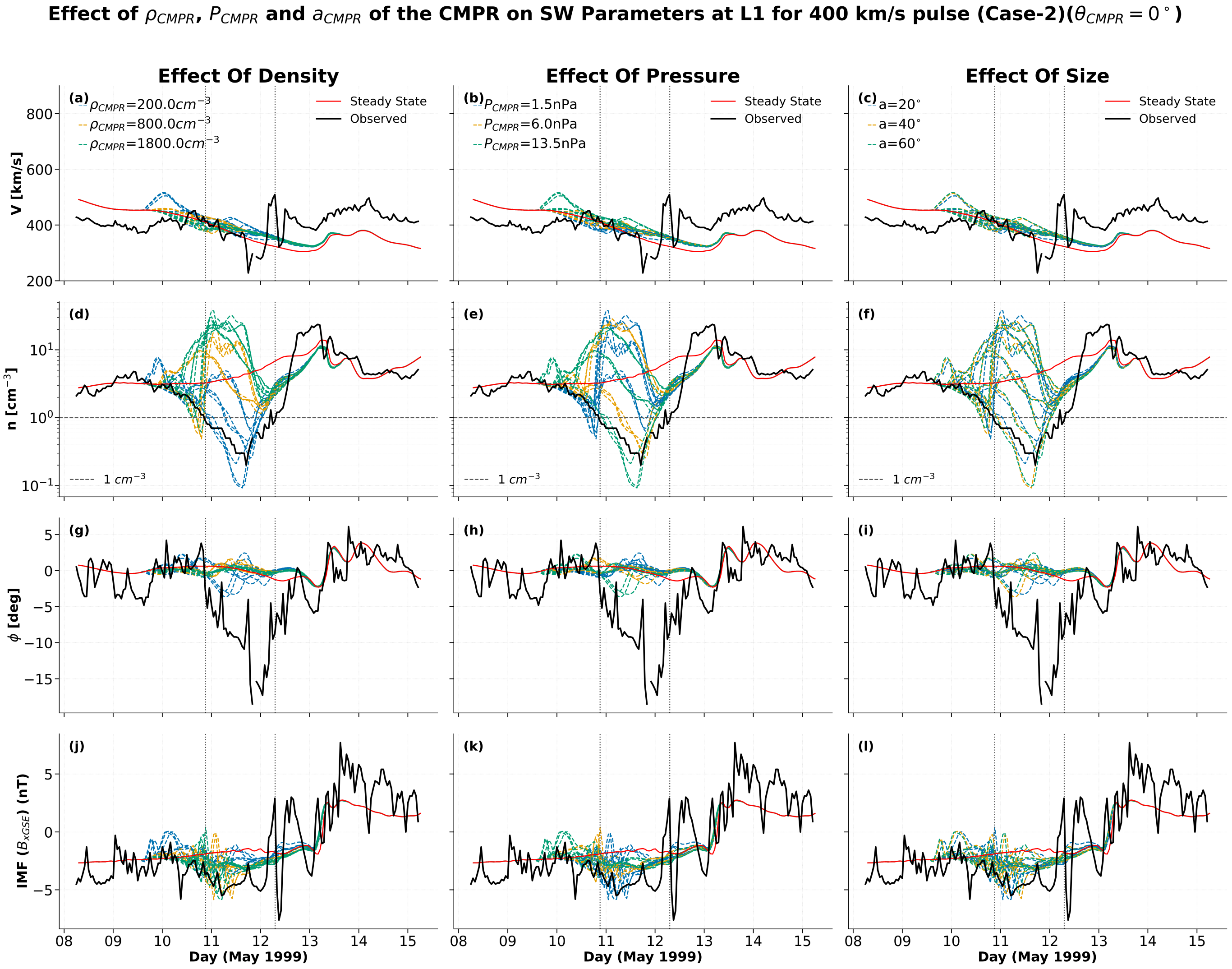}
    \caption{Similar to Figure 3 for Case 2 of the parametric choices and for 400 km/s pulse velocity.}
    \label{fig:restc2_lat0}
\end{figure}

 The major difference is that for Case 2, SWD can also occur for a pulse velocity of 400~km/s as shown in the Figure \ref{fig:restc2_lat0}. However, this occurs only for the lowest inserted density of 200~cm$^{-3}$ and with a larger pressure as shown in Figure \ref{fig:restc2_lat0}. In these cases, the density observed at L1 is directly related to the initial density of the inserted pulse, indicating that an SWD is produced by the over-expansion of the 400 km/s pulse itself as shown in Figure \ref{fig:restc2_lat0}(d) unlike for the pulse of speed 200 km/s (Figure \ref{fig:fig_re_b}(d)) .
For speed 400~km/s the corresponding values of flow angle at L1 does not match with the observations and remains independent of the size of the pulse, in contrast to the pulse of speed 200 km/s. In addition, most of ensemble results for speed 400~km/s exhibit a period of enhanced density ahead of the SWD region, which is not present in the observations. Furthermore, the simulated velocity at L1 in this case also shows poorer agreement with the observations compared to Case 1. 
Thus, although a low-density pulse propagating at a relatively high velocity (400 km/s) can produce an SWD at L1 through the over-expansion of the pulse, the observed density enhancement ahead of the SWD and the mismatch in the flow angle suggest that this mechanism is unlikely to be responsible for the present event.
A comparison of the results from Cases 1 and 2 further highlights that, for an SWD to be produced through over-expansion of the pulse itself, the insertion speed of the pulse must exceed the speed of the ambient solar wind. This condition prevents the trailing ambient plasma from catching up with the pulse before it reaches Earth.


\section{Conclusions}
\label{sec:conl}

We report on the results of the first global MHD simulation to reproduce the famous 11 May 1999 solar wind disappearance (SWD)  event. Our simulations reveal that the occurrence of SWD such as the 11 May 1999 event is not possible in a steady state simulation. By  modeling a partially data-constrained pulse introduced at the inner boundary of the heliosphere to mimic the conditions during an SIR, we explored how different pulse parameters influence the formation and evolution of the density depletion region and identified the key factors that control the occurrence and severity of the observed SWD event. Our simulations provide a better insight into heliospheric conditions that are responsible for the occurrence of such events.

We identify two distinct and independent mechanisms responsible for producing SWD at L1. In the first mechanism, an inserted slow-moving pulse acts as a barrier or ``wall,'' leading to the excessive expansion of the ambient solar wind ahead of it. In the second scenario, the inserted relatively fast pulse itself undergoes substantial expansion, resulting in the formation of a DDR at L1. 
These two mechanisms exhibit distinct responses to variations in the input pulse parameters. A comparision of the two mechanisms, suggest that over-expansion of the pulse itself is unlikely to be responsible for the present event contrary to that reported earlier by \cite{jan:2005,jan_comp:2008}. Our simulations indicate that to effectively produce a DDR through this mechanism requires a fast pulse with very low inserted density and  high pressure. Moreover the flow angle at L1 does not match with the observations for this case. 
Therefore we suggest that for the present case, SWD at L1 results from the blocking of the solar wind flow behind the pulse.  
We emphasize that our findings are consistent with the earlier interpretation of this event by \cite{jan:2005,jan_comp:2008}  in terms of a “pinched-off” slow solar wind. Our simulations also indicate that a detached plasma structure is required to produce the DDR at L1. In particular, the slow-moving pulse acts as a propagating “wall” that impedes the faster ambient solar wind approaching from behind, leading to compression behind the pulse and enhanced expansion of the ambient solar wind ahead of it. This expansion results in a substantial reduction in plasma density, producing the observed DDR at L1. The proposed scenario is conceptually consistent with the “wall” interpretation of the compression region associated with an SIR, as discussed by \citet{pizo:1989,pizo:1991}, and with the treatment of a compression region as a transient structure propagating through the heliosphere by \citet{rout:2023}.

Our simulations demonstrate that the speed and size of the detached plasma pulse are crucial in determining the extent of ambient solar wind expansion and the resulting density depletion. These findings provide a plausible physical explanation for the extreme SWD event observed at L1 on 11 May 1999. It also provides insights into the role of interactions between transient plasma structures and the ambient solar wind in generating exceptionally low-density conditions in the heliosphere.

In summary, despite the simplified assumptions adopted for global MHD simulations, for the first time we successfully reproduce the key observational signatures of the extreme solar wind disappearance event of 11 May 1999. Our results provide new insights into the large-scale heliospheric dynamics responsible for this phenomenon and constrain the characteristics of the associated transient. Besides providing the first test of the proposed mechanism responsible for this extreme event, our study offers a comprehensive understanding of the associated phenomena. Validating the proposed methodology using other reported SWD events and  incorporating a more realistic representation of the magnetic field of the associated transient will be the focus of our future work.
\begingroup
\let\internallinenumbers\relax
\begin{acknowledgments}
The authors have used pfsspy \citep{pfss:2020}. The data used in this study are all publicly available. We acknowledge the use of in-situ data at L1 from the OMNI database using pySPEDAS \citep{pyspd:2024}. The MHD simulation was performed on the Param Vikram-1000 High Performance Computing Cluster of the Physical Research Laboratory (PRL). We acknowledge the use of the synoptic radial magnetogram from the MDI instrument available on the Joint Science Operations Centre (JSOC) website (\url{http://jsoc.stanford.edu/MDI/MDI_Magnetograms.html}).  We acknowledge the Sunpy community \citep{sunpy_community2020}. We acknowledge the use of pyPLUTO \citep{pypluto:2025} tool to visualize the output data from PLUTO code. 
\end{acknowledgments}

\endgroup

\bibliography{manu_cur}{}
\bibliographystyle{aasjournal}

\end{document}